\documentclass[sigconf,nonacm]{acmart}
\begin{document}
\title{Did the Finding Go Away? Evidence for Closing Automated Code Review Findings}
\author{Xuechun Luo}
\email{lexiluo1222@gmail.com}
\author{Weicheng Wang}
\email{weichengw95@gmail.com}
\authornote{Corresponding author.}
\begin{abstract}
A code review finding can disappear because someone fixed the code, because a review did not cover the file, or because the report did not display the finding. These cases call for different actions. We study what a maintainer can conclude from the records that existing tools produce. We use three single-file public repairs in CPython, NumPy, and Apache HBase, together with authored controls. In our paired controls, the same empty report followed both a repair and an unchanged finding. Broader reporting recovered findings that were scanned but not displayed. File selection and completion records distinguished a completed check from one that did not select the target. The history updater preserved warning identity across recurrence. Its native class inventory distinguished field removal from partial analysis in a stock scanner workflow, while warning records with the same coverage metadata could not establish repair. We give a conservative rule for using these records together and identify which conclusions still need an independent source check.
\end{abstract}
\maketitle
\hypersetup{pdfsubject={Private review copy}}
\section{Introduction}

A maintainer fixes one item in a pull request and asks an automated reviewer to check the result. The new report is quiet. Should the maintainer close the earlier finding? The answer depends on what was checked and what the report shows. A complete scan can find that the identified construct no longer exists. A scan of a different file can also appear quiet. So can a report that shows only diagnostics on added lines. In the last two cases the original issue may still be present. The expected empty-report collisions serve as controls. The measurements of interest are which native receipts resolve those collisions and what breaks when existing reports are composed.

Existing tools already supply ways to inspect these distinctions. Reviewdog offers both diff-filtered and unfiltered reports. Ruff lists selected files. SpotBugs can merge observations across releases, including cases where a warning reappears. Code scanning products distinguish some administrative actions from automatic closure. These features are useful when their outputs reach the maintainer and refer to the same revision. We do not ask whether any one tool implements a new state machine. Instead, we ask what can be decided from an actual handoff: a narrow review report, the broader result list, or the result list accompanied by evidence of what the scan covered.

This question is distinct from whether a model should accept or reject a candidate finding. Prior work on detector-validator systems tests how to judge the evidence for a proposed finding~\cite{agentic}. Other work compares a critique against a targeted repair and an unrelated change~\cite{civer}, or evaluates whether a model follows the same finding over multiple review rounds~\cite{mcr}. We take the original finding as given and compare the current code, scanner observations and saved records separately. The issue is not that a scoped tool should always report more. A scope restriction can be correct by design. The question is whether a quiet result is sufficient evidence to close an earlier finding.

Consider two sibling revisions. One removes an unused import. The other changes an unrelated comment and leaves the import untouched. The raw scanner distinguishes these revisions in our tests, but a report limited to the changed lines can be empty in both. Now consider a third run that selects a different file. Even the full report from that run can be empty. The first ambiguity can be resolved by retaining the broader result. The second needs information about the run itself. A stored warning history can establish that a warning disappeared from its inputs without explaining why.

In this paper, we make three contributions. First, we define the evidence needed to distinguish a finding that remains visible, one that is observed but not displayed, and one that was not checked. We separate each state from the independent condition of the source. Second, we measure which distinctions the supported outputs of released tools retain. We use three exact single-file public repairs, two in Python and one in Java, and do not count an unchanged Java blob at two commits as an additional source state. We credit the existing broad and per-result views when they answer the narrower question. Third, we give a conservative record reader and measure its normalized receipt size. The reader uses file inventory and invocation status to preserve uncertainty, rather than turning an empty result or a change-of-status label into a decision about repair.

The scope is a controlled measurement of evidence for benign findings, not a study of vulnerabilities missed in production. The public repair examples ground the source predicates; most of the comparison conditions are deliberately staged. No deployment frequency or security impact is estimated. The paper's practical implication is narrow: close an earlier finding on evidence appropriate to that finding, not on a quiet report alone.

\section{Related Work}

\subsection{Checking an earlier review judgment}

AgenticSCR decomposes secure review into a detector and validator, using repository context and security-focused evidence to decide whether to retain a candidate~\cite{agentic}. It studies the quality of findings and a shadow-deployment triage path. A locally produced decision is not evidence that a later report retained the same finding or rechecked the same code. CIVER makes this difference particularly clear. It holds a critique fixed and compares its score under a targeted repair and unrelated changes~\cite{civer}. The expected response to those interventions is already established as a useful validity test. We use the contrast to control the code condition, but do not claim to introduce it. Our observed variables are the records at different reporting boundaries.

SWE-PRBench uses historical pull request feedback and compares reviewed changes, contexts and comments~\cite{swepr}. CR-Bench-v2 studies known bugs and per-comment utility~\cite{crbench}. Human feedback, a developer action and a benchmark target each answer different questions. A comment can prompt a change without proving the proposed explanation, and an unaddressed comment need not be false. CodeReviewBench follows suggestions into later actions and explains the limitations of those signals~\cite{coderev}. We avoid using a publisher's change-request label or a maintainer's response as the source-truth oracle for our cases.

MCR-Bench explicitly models new, open, resolved and reopened states across review rounds~\cite{mcr}. That result rules out a broad claim that automated review needs its first lifecycle benchmark. It measures whether a reviewer understands a multi-round record. We instead hold the finding and focal source revision fixed, compare actual released records at different layers, and ask which answer survives a handoff. Administrative reopening and recurrence after a genuine fix remain different events. We do not measure human dismissal histories in this study.

\subsection{Tracking static-analysis findings}

DeepFWI compares SpotBugs observations before and after natural Java bug-fixing commits and manually checks a subset for repair attribution~\cite{deepfwi}. Kang et al. show why a disappeared warning is an imperfect label, including incidental removal and unknown outcomes~\cite{retrospective}. We do not claim a first natural warning-repair comparison. Our question concerns which parts of the evidence survive supported report selection and composition. Warning identity across revisions is a long-standing problem. ViolationTracker uses code motion and branch structure when building histories and distinguishes fixes from deletions~\cite{violation}. StaticTracker evaluates matching and different ways a warning can disappear~\cite{static}. These studies already go beyond equating a coordinate with a persistent identity. Hu et al. pair underlying warnings with source suppression histories~\cite{hu}. We do not repeat or extend their suppression work. We instead measure directly when ordinary report scope or an incomplete observation prevents a reviewer from interpreting the current record as a repair.

SonarQube documents rule, line, and hash-based matching, explicit administrative dispositions, and restoration of some earlier issue histories~\cite{sonar}. Our pinned Community Build source read confirms that automatic closure and issue removal for disabled rules are different branches. This is capability and implementation evidence only. Exact dependency retrieval was denied, so we did not run or score SonarQube. SpotBugs supplies an executable local warning history comparison~\cite{spotbugs}. Its updater can preserve identity without receiving the source predicates needed to validate a fix. We run it with benign reports and examine the fields that the released tool actually stores.

Semgrep documents a distinct Removed category for changed rules or excluded paths, and excludes those removals from its fix rate~\cite{semgrep}. CodeChecker also distinguishes scope and rule availability, and explicitly warns about replacing a stored run with partial input~\cite{codechecker}. These established approaches rule out claiming first scope-aware lifecycle handling. Semgrep was not executed. We tested CodeChecker's local report-set comparison, but not its analyzer, incremental reconciliation, or server-backed lifecycle. GitHub code scanning documents fingerprints, branch alert histories, dismissal reasons, and PR annotation constraints~\cite{ghsarif,ghtriage}. A finding absent from an inline surface need not be absent from a broader platform view. CodeRabbit documents comparison across snapshots and distinguishes findings that remain, are addressed, or were skipped in its Explain feature~\cite{rabbit}. Copilot documents false positives and missed issues and advises using human review alongside its code review~\cite{copilot}. We give these capabilities credit, but report no execution or failure of those hosted products. A local export from a released scanner is not the platform that might display it.

\subsection{Report interchange}

SARIF distinguishes analysis invocations, artifacts, occurrences and baseline states~\cite{sarif}. It explicitly distinguishes a diagnostic exit code from unsuccessful execution. Its JSON schema permits omission of \texttt{ruleId} and \texttt{results}, but the normative results contract is conditional: a completed report with no detected results calls for an empty array; missing or externalized results are not necessarily a logical empty set. The schema-valid empty producer reports in our compatibility test do not establish that producer's full conformance to the prose standard. Actual consumers may require a narrower input contract. A schema-valid report is not, by itself, proof that a downstream consumer can use it or that all relevant source and rules were checked. Microsoft SARIF Tools provides both issue-type comparison and a per-result CSV export~\cite{ms}. We exercise both and preserve a specific composition failure without generalizing it to SARIF itself.

\subsection{Incremental analysis and reviewer-facing measurements}

Tricorder already separates generated findings, changed-line presentation, and distinct feedback denominators; it provides an alternative view of unchanged-line results~\cite{tricorder}. We therefore credit broader scope as established practice, not a new mechanism. LintEval compares lint changes and preserved test behavior, matching alerts by rule and sanitized message~\cite{linteval}. Our same-rule control isolates why retention of per-occurrence locations matters even when count transitions are correct. The recent comparative study of Python linters also distinguishes environment, scope control, rule specification and result handling~\cite{linters}. These dimensions are inputs to the evidence reader. Existing incremental work compares recomputation with full analysis on analysis facts~\cite{incsfs}; we do not claim that scope receipts are a new incremental analysis algorithm or that their small measured size implies any runtime savings.

\section{What the Records Need to Establish}

\subsection{Four distinct questions}

A \textbf{finding} is the particular code concern that the operator wants to follow. It is not merely a rule name. For example, two findings can concern separate unused imports even if they have the same rule identifier. An \textbf{observation} is an occurrence produced by a named analyzer in one invocation. A \textbf{display record} is the output of a reporting surface, including its scoping rules. A \textbf{disposition} is an explicit decision or lifecycle state, such as dismissal, closure, or historically present. Finally, the code predicate is evaluated on a named revision independently of the reported state.

The distinct evidence questions are summarized in Table~\ref{tab:questions}.

\begin{table*}[!ht]
\centering\small\setlength{\tabcolsep}{2.3pt}
\caption{Four questions that require different evidence.}\label{tab:questions}
\begin{tabular}{p{0.22\textwidth}p{0.32\textwidth}p{0.4\textwidth}}
\toprule
Question & Evidence needed & What absence alone cannot say \\
\midrule
Did the tool examine the file? & Selected files and valid invocation & An empty report does not attest scope \\
Did the finding reach this view? & Raw result, rendered view and scope & A report filter can omit an existing finding \\
Is this the earlier finding? & Comparable runs and a validated occurrence join & Rule totals do not identify occurrences \\
Was the source fixed? & Independent reference for the exact revision & Neither a new scan nor an administrative closure is always sufficient \\
\bottomrule\end{tabular}\end{table*}

These distinctions have immediate consequences. If an analyzer never selected a file, we cannot infer absence from its report. If it emitted a diagnostic that a display filter did not retain, we can say the finding is absent from that surface while present in the raw report. If the header or status says that a scan is complete, absence can be interpreted within the qualified configuration. It still cannot certify source repair without a justified correspondence between the analyzer's output and the code predicate. A system may intentionally preserve an earlier identity because a new report matches it. This does not establish that the underlying source stopped and restarted exhibiting the concern.

\subsection{Reading a quiet result}

Let a reader receive a record R and need to decide whether a fixed, known source predicate holds at a named revision. If two evaluated cases have identical R and opposite reference states, any deterministic reader restricted to R must return the same answer for both. It cannot give two correct categorical answers. A randomized reader does not obtain more evidence from those same bytes. This is an ordinary observability argument. It is not a theorem that a product's complete logs must lose information. In our study the interesting question is which of the native records actually collide, and which supported broader records differentiate the cases.

The same argument applies to occurrence identity. A correct aggregate may say that one warning exists outside a displayed view. It cannot name that warning if either of two earlier findings could account for the same summary. A type-count comparison has no reason to preserve every location. A reader who needs a location has to retain the per-result view or a supported link to it. An operator with both commits or a complete earlier report has more information than an operator with the latest comment. We do not claim that all plausible readers, or all versions of the same product, see the same R.

\subsection{Scope, identity, and repair}

When a scan was attempted, the reader needs a compatible revision/configuration, selection evidence for the relevant artifact, a valid run, and a way to join the older finding to current observations. We use exact known source anchors in the archival pair and do not infer identity from a nearby coordinate. Distinct states are reported for an observed target, a selected and completed run without that observation, a target not selected, an invalid run, and unknown evidence. \texttt{Selected and complete} in our experiments is a narrow statement about the tracked file under the frozen configuration. It is not proof that every program path or every analyzer was exercised.

A formal consumer rule follows: do not assign \texttt{fixed} from any of these scan states alone. For instance, when a target is selected but is not emitted in a later complete run, record comparable non-observation. An independently checked source change can additionally establish the repair. This rule is deliberately narrower than a product integration proposal. It leaves unknowns visible and lets a maintainer use a better existing source certificate where one is available.

\section{Study Design}

\subsection{Questions and units}

We ask three questions. Which native outputs conflate independently known source conditions? Which supported outputs or dispositions distinguish those cases? What narrow handoff can recover an observation state, and what still requires inspection of source? We evaluate matched cases under unchanged tool versions. A source-file history, a generated recurrence history, and a read-only report-comparison replay have separate units. Two output formats for a single report are not two independent experiments. Repeating a tool on an edited companion file does not make the edit historical.

We register observations along four axes: the reference condition at the booked location, upstream raw detection, current reporting or history evidence, and eligibility to answer the operator's question. We retain unreadable, invalid, or unverified states. In particular, if an intended scan fails partway through, the emitted warnings can be useful observations; they do not establish which absent warnings were resolved. We retain the distinction between parsing a valid structure, obtaining a complete run under the chosen settings, and validating the proposed code predicate.

\subsection{Go controls and positive qualification}

We first exercised Reviewdog 0.21.3 against its upstream added-line range test~\cite{reviewdog}. We used the locations supplied by the authors, mapped them to its documented CLI input, and supplied the same patch. The default scope printed the expected three of five locations; no filtering printed all five. This is a replay of that author fixture through the released command, not the entire upstream test suite. Setting the documented failure level also separated diagnostic visibility from the process exit code in the author control. The analysis and report both ran locally with no hosted fallback.

The first benign history uses an ordinary format-string type mismatch in a short Go routine. A separate Go test runs with vet disabled and compares the resulting label to a constant. The baseline line is observed, its repair passes the test, and an unrelated edit leaves the behavior and diagnostic unchanged. The analyzer is Go vet 1.27.3. We send the diagnostic through two supported Reviewdog views and separately run the released golangci-lint 2.15.0 package analysis and new-issue view~\cite{golangci}. GolangCI uses its shipped \texttt{govet} analyzer for this comparison. We do not count that as a second independent detector family or interpret the default all-linters profile from it.

A second authored history has two benign formatting findings. Independent named tests establish each source predicate. Each of two siblings repairs one of the findings and leaves the other. We save the whole native Reviewdog SARIF reports and its diagnostic, reportable and filtered counts under documented debug logging. The native comparison yields exact report digests, not a deliberately reduced subset. Comparing the aggregate values only is explicitly a separate observer boundary. We do not compare wall-clock timestamps as issue identities.

\subsection{Public repairs and paired observation controls}

Two independent source checks admitted the exact CPython and NumPy maintenance revisions~\cite{cp,np}. The CPython target is the unused \texttt{re} binding in the standard-library name generation script; the NumPy target is the unused \texttt{struct\_ufunc} alias in a deprecation test. An independent intake pinned exact Git objects, file hashes, and the license files. We inspect the exact file and check that the bound name has no use in its locally inspected scope, and that the child removes the import. We make no claim about possible initialization effects of imports in other contexts. We never execute or import the downloaded modules. An additional admitted CPython binding from the same commit and an initial CPython pilot are not independent histories in the main comparison.

Each trajectory has a historical initial and repaired file, and three ordinary controls: an unrelated comment addition, a scan selecting only a neighboring benign file, and a syntax-error fixture in addition to the tracked file. Source truth is independent of Ruff's selected output~\cite{ruff}. For the control edit, the parsed module tree is unchanged. Only the exact initial/fix pair is naturally occurring. The controls are not historical events, historical non-fixes, or production scanner failures. Git scratch snapshots supply the local comparison. We neither execute old repository code nor replay an actual hosted PR.

We verify Ruff 0.17.6 on four known-answer authored conditions before applying the pinned \texttt{F401} rule. Its native RDJSON output enters released Reviewdog unchanged. We also obtain Ruff's selected-file inventory with the same file selection and surrounding sandbox inputs. Both commands are checked against the same file hashes during their invocation. The parse-invalid case is excluded from render comparison and its emitted target is retained as a partial observation. The initial attempt stopped on a scorer mismatch: NumPy's native message gives the imported module, not the source alias. We kept that result and prospectively repaired only the named match rule. The second attempt's two full matrices alone supply the current comparison.

A prospective historical tranche across five additional projects returned access refusals at license preflight. No candidate discovery was performed on those projects, and we do not reinterpret them as clean scans, misses, or evidence that no usable histories exist. A previously considered independent workbook had no admissible benign rule keys in the permitted metadata. These exclusions limit the paper's natural evidence. We report actual cases, not a prevalence estimate.

\subsection{Report comparison and native warning history}

We qualified Microsoft \texttt{sarif-tools diff} 3.0.5 with an unchanged upstream benign test and seven authored comparisons in both documented output modes. Its complete reports cover an actual removal of a benign formatting condition, an unrelated edit with the finding retained, a line shift and added and reordered types. The changed-lines-only control was authored at this stage, separate from the later native producer chain. The primary curated instrument here is report comparison; it does not analyze source.

Next we compose the actual released Reviewdog outputs from the second Go history with the released comparator. We preserve all six verified SARIF inputs and both native composition failures. A first attempt needs a \texttt{ruleId} for each diagnostic. A once-keyed copy still cannot read a known empty producer run that omits the array. A separately labeled adapter adds a single stable rule identifier for the one known rule and an explicit empty array only for the recognized empty completed records. It does not turn unavailable results into empty ones. After this narrow compatibility arm, we compare both the issue-type summary and CSV. We make no generic claim that all reports can be safely normalized this way.

We also exercise SpotBugs 4.10.5 \texttt{Update} directly on benign prepared warning histories. This released offline component merges native BugCollections, preserving previous sequence metadata. The versioned source explicitly disables scanner analysis in this command. The nine booked runs distinguish unchanged, fixed, unobserved, class absent, repeated post-absence and resumed identities, distinct new warning, and the supported option that prevents resurrection. Synthetic source anchors label the independent condition, but the updater only gets the corresponding report records. Native identity and flags are compared with published source and frozen expectations, not used as source gold. No security analyzer fixture or hosted service is used.

\subsection{Scope, occurrence and accumulation controls}

We added a two-state replay of an exact Apache HBase repair: a single indentation tab in a documentation helper, then the same line with spaces. A direct earlier commit has the same blob as the repair parent, so it provides a same-input control and not another source state. Only line-preserving, leading-indentation-only edits qualify for this Java replay. We also ran the released Checkstyle rule on authored branches with an earlier tab and with or without the focal tab. Both runs used the same file scope; we compared the default first-occurrence view with the supported all-lines setting. The separate Ruff fixture uses a fixed file and two documented effective rule selections, with a known-answer control for each rule.

The stock SpotBugs scanner-to-updater study uses three related authored Java fixtures, with source, compiled artifact, and application-class receipts. The original two-rule qualification failed. A separate qualification admitted only unread fields and enabled the shipped summary visitor. The CodeChecker experiment uses the released local CLI on prepared benign metadata. It compares accumulated and reconciled report directories and preserves a deliberately incomplete replacement as a separate control. No server, analyzer, or historical CI environment is used in that experiment.

\section{Results}

\subsection{Absence in a display view does not imply repair}

Across the two reporting tools, Table~\ref{tab:go} compares changed-line and broader views.

\begin{table*}[!ht]
\centering\small\setlength{\tabcolsep}{2.3pt}
\caption{One authored Go history with shared analyzer family; two distinct reporting integrations. Values count the named diagnostic.}\label{tab:go}
\begin{tabular}{p{0.16\textwidth}p{0.11\textwidth}p{0.17\textwidth}p{0.17\textwidth}p{0.15\textwidth}p{0.15\textwidth}}
\toprule
Condition & Go vet & Reviewdog added & Reviewdog broad & GolangCI new & GolangCI whole \\
\midrule
first & 1 & 1 & 1 & 1 & 1 \\
fixed & 0 & 0 & 0 & 0 & 0 \\
unrelated & 1 & 0 & 1 & 0 & 1 \\
\bottomrule\end{tabular}\end{table*}

In the Go control, Reviewdog and golangci-lint both initially showed the known warning. Both narrow outputs went quiet for the true repair and the unrelated edit. Both broader views reported the remaining warning in the unrelated case. This was an expected consequence of their documented scope. The scanner did not miss it. In the Reviewdog SARIF experiment the diff-scoped records for the two successors were byte-identical. The debug summary distinguished the absence of a diagnosis from a diagnosis that was filtered out. Thus, if the operator asks only whether a warning was observed and filtered, retaining the stock summary can be enough in this case.

The second Go history shows a question the summary does not answer. After each real repair, Reviewdog's debug counts were one input, zero reportable, and one filtered. However, the surviving finding was different. Both diff-scoped native reports were byte-identical. The two supported broad reports named the correct different locations. The conjunction of the narrow report and the counts still cannot answer which item should remain open. A full diff and independent code check could answer it by other means. We do not equate that stronger evidence boundary with the later report.

\subsection{The broad report needs comparable scope}

Table~\ref{tab:cohort} separates the historical snapshots from the authored controls.

\begin{table*}[!ht]
\centering\small\setlength{\tabcolsep}{2.3pt}
\caption{Two exact public parent/repair file pairs and three authored controls per pair: unrelated edit, target not selected, and parse-invalid. Raw target hits in invalid runs are observations, not evidence of completion.}\label{tab:cohort}
\begin{tabular}{p{0.11\textwidth}p{0.16\textwidth}p{0.12\textwidth}p{0.1\textwidth}p{0.1\textwidth}p{0.3\textwidth}}
\toprule
Project & Condition & Raw target & Added & Broad & Scope reader \\
\midrule
cpython & initial & 1 & 1 & 1 & reported \\
cpython & repair & 0 & 0 & 0 & selected complete no observation \\
cpython & unrelated & 1 & 0 & 1 & reported \\
cpython & not selected & 0 & 0 & 0 & not selected \\
cpython & invalid & 1 & n/a & n/a & invalid \\
numpy & initial & 1 & 1 & 1 & reported \\
numpy & repair & 0 & 0 & 0 & selected complete no observation \\
numpy & unrelated & 1 & 0 & 1 & reported \\
numpy & not selected & 0 & 0 & 0 & not selected \\
numpy & invalid & 1 & n/a & n/a & invalid \\
\bottomrule\end{tabular}\end{table*}

Both anchored public files gave the same qualitative pattern. In the historical parents, the named target was detected and rendered in both views. In the true historical repair, no target was emitted. In the authored unrelated continuation, the target still appeared in Ruff and in Reviewdog's no-filter output, but did not appear in the changed-lines report. When a different file was checked, neither view contained the target because the analyzer did not receive the tracked file. Across the three quiet conditions in each project, the added-line reports had identical bytes. The broad output disambiguated the first and second conditions when the tracked file was selected; however, it was byte-identical for the repaired and not-selected cases. This is a comparison of one exact scanner configuration and defined report boundary, not a diagnosis of either codebase's historic CI tools.

We therefore inspected the actual stock file inventory and run status. The selected-file receipts distinguished the repaired file, which was selected, from the unchanged file that was not. In both invalid runs the target diagnostic appeared, and the records also carried an \texttt{invalid-syntax} diagnostic. The incomplete studies were not promoted to clean outcomes. The cases show that run eligibility is a separate evidence item even when an analyzer accounts for some findings. They also show that a native reporting view cannot compensate for missing scope without another observation. We do not interpret target absence in a selected file as a semantic repair certificate. We already had the independently checked repair snapshots for that claim.

The retained compact file-scope and status representation ranged from 146 to 202 bytes across the ten booked records in this study. It includes the selected relative path list, exit status, eligibility, rule and native output digest. This is the measured encoded metadata size, not the size of storing the reports, a signature, or a guarantee of complete invocation provenance. The difference is small for these single-file and two-file runs. We do not use it to estimate a cost for a large monorepo.

\subsection{Type-level changes do not identify individuals}

On prepared valid input, the released Microsoft comparator correctly reported no type change when a full later report retained the finding, and one eliminated type when a true repair supplied an empty report. It reported the same eliminated type from the separately prepared diff-scoped empty report of a still-present case. Both JSON and console outputs for those two empty-input comparisons agreed. This is a report-level rule, not a false claim by the tool that code was repaired. In particular, we do not reinterpret its type counts as matched per-instance removals.

We found a separate interoperability issue in the native composition. All six unmodified Reviewdog reports passed the bundled SARIF 2.1.0 schema. The comparator rejected the initial nonempty report at its direct lookup of optional \texttt{ruleId}. After a separately identified adapter added the known single rule, it rejected the later empty diff-scoped report at its direct lookup of \texttt{results}. Neither rejection is scored as zero findings. With the additional explicit empty array for the already verified empty reports, the two tools composed in the controlled fixture. This does not establish incompatibility for other producers, format profiles, or versions. Nor do we claim the study adapter is a general solution to combining report formats.

On the compatible full-report pair, the two different partial repairs yielded identical type comparisons. Comparing the two full sibling reports to each other recorded no type-count change. This comparison does not require trimming a result or deleting a field from the native output. In the released CSV view, however, one output named the right file as the survivor and the other named the left. We credit the stock per-instance export. When the question concerns one earlier warning rather than a count, the format and output choice determine what the operator can see.

\subsection{History can preserve identity without diagnosing repair}

Table~\ref{tab:history} compares the released updater's records with the frozen expectations.

\begin{table*}[!ht]
\centering\small\setlength{\tabcolsep}{2.3pt}
\caption{Nine executions of released SpotBugs Update on prepared warning reports. The two disagreements concern only the introduced-by-change flag.}\label{tab:history}
\begin{tabular}{p{0.31\textwidth}p{0.44\textwidth}p{0.18\textwidth}}
\toprule
Authored history & Stored version intervals & All frozen fields match \\
\midrule
unchanged & 0 to live & yes \\
fixed & 0 to 0 (removed by change) & yes \\
temporarily unobserved & 0 to 0 (removed by change) & yes \\
deleted class & 0 to 0 & yes \\
same reappearance & 0 to live & yes \\
same after synthetic fix & 0 to live & yes \\
different reappearance & 0 to 0 (removed by change); 2 to live & no \\
no resurrections & 0 to 0 (removed by change); 2 to live & no \\
same after class absence & 0 to live & yes \\
\bottomrule\end{tabular}\end{table*}

All nine released SpotBugs updater commands completed. Seven matches cover all frozen fields. Two predictions expected a true introduced-by-change flag on a new live record, but the packaged updater returned false. The expected and actual alive/dead version identities still agreed in those cases. From the pinned source and packaged bytecode we verified why the auxiliary flag was not set: the relevant lookup returns no class stats when the parser has marked class stats present, and the updater gates that flag on the lookup. We keep the auxiliary discrepancies rather than calling them successful after reading the implementation. This is not a detector error rate.

For fixed versus later unobserved, the stored warning record was identical, including the removed-by-change flag. These histories deliberately supply the same warning absence and persistence metadata with different code witnesses. This does not show that a full native scanner could not distinguish those source files. The updater does not read the source snapshots. Rather, it verifies that the native history record alone cannot certify a repair for this input. With class absence, the removal flag differs, as expected. The flag conveys evidence about the supplied collection, not a proof that a source file was physically deleted.

The default updater restored the older identity when the same warning returned. The documented no-resurrections mode preserved the dead prior record and produced a new live identity. Distinguishing those identities is a useful result, and our observations are consistent with the supported intent of the option. Neither choice determines whether a developer reintroduced the concern or a later scan observed a concern that had remained. We claim neither an error on real code nor that any warning tracker should infer source truth from its reports alone.

\subsection{What changes when the updater receives actual scanner coverage?}

The prepared XML experiment deliberately holds coverage metadata constant. We separately tested a released scanner-to-updater chain on three related authored Java miniatures. We compiled only those source fixtures and did not run their programs. The unmodified SpotBugs scanner ran offline with explicitly selected ordinary unread-field reporting and the released nonreporting summary visitor. The first qualification detected an unread field but did not detect its dead-store positive or emit a class inventory. We retained that failed gate. A prospective amendment qualified only the unread-field family and enabled the shipped summary visitor; the original field positive and negative fixtures and the class inventory then passed. This is one rule family, not two, and not an evaluation of the default scanner profile.

Each miniature has a full-scope initial scan, an ordinary edit, a line shift, a field-removal branch, and a recurrence. Separate branches include a companion-only scan and a missing build-artifact attempt, each followed by a full scan. Across 27 attempts there were 18 target observations, three comparable full-scope runs without the target after field removal, three companion-only runs, and three unsuccessful attempts. The latter produced no XML result and were not supplied as an empty negative. All source conditions concern only the presence and use of an authored field, not general semantic repair. We use source, compiled artifact, argument and configuration receipts plus the native application class inventory to determine whether a comparison is eligible. The inventory is an application-component observation, not a certificate that all rules or execution paths were analyzed.

The six update plans are summarized in Table~\ref{tab:java}.

\begin{table}[!ht]
\centering\small\setlength{\tabcolsep}{2.3pt}
\caption{Eighteen native history updates reuse 27 scanner attempts in three authored Java fixtures. The failed scan is not supplied as an empty update.}\label{tab:java}
\begin{tabular}{p{0.42\columnwidth}p{0.08\columnwidth}p{0.2\columnwidth}p{0.17\columnwidth}}
\toprule
Updater branch & Runs & Warning & Removal flag \\
\midrule
Unrelated edit and line shift & 3 & live, first 0 & false \\
Full scan after field removal & 3 & dead, last 2 & true \\
Companion-only scan & 3 & dead, last 2 & false \\
Full recurrence after removal & 3 & live, first 0 & false \\
Full recurrence after partial scan & 3 & live, first 0 & false \\
Valid history excluding failed scan & 3 & live, first 0 & false \\
\bottomrule\end{tabular}\end{table}

The updater consumed the stock XML unchanged in 18 comparisons, with shared inputs across prefixes. In all three fixtures, the history retained the original identity through the line shift. For the field-removal branch, it recorded the earlier warning as dead with the removal-by-change flag true. For the companion-only branch it recorded a dead warning with that flag false. The class inventory therefore supplied a distinction that the earlier XML control did not give it. We credit this native distinction. In the corresponding recurrence comparison, the identity was restored. A separate intake still treats the companion-only run as unknown for the target and retains failed attempts outside the updater's observation sequence. The difference between the two removal flags does not by itself constitute a proof of repair. Thus the prepared and scanner-produced results are compatible: the outcome depends on what the run actually reports about coverage.

\subsection{Selected files are not the same as active rules}

We ran the released Ruff 0.17.6 under two documented single-rule profiles on one authored benign file. The unused-import task reported its known target before repair. The newline-style task reported its own independently verified positive control. After the import repair, the import task produced the same two-byte \texttt{[]} as the newline-style task did on the unchanged file. Both selected the same file and returned success. The released effective-settings output identified F401 in the first run and W292 in the second. Thus the file inventory and status together were insufficient to establish that the same rule was checked. The settings record correctly makes these two runs noncomparable for the import finding. SARIF already supports invocation-level rule overrides; our result concerns the records actually emitted by this release~\cite{sarif,ruff}.

\subsection{The native first-occurrence view and its supported alternative}

We ran released Checkstyle 14.4.0 with its documented FileTabCharacter rule, both at the default first-occurrence setting and with \texttt{eachLine=true}~\cite{checkstyle}. In one authored Java history, each of two branches contained an earlier tab on a comment. One branch also retained the originally tracked later tab; the other corrected it. The two default XML reports were byte-identical and showed the earlier tab only. Thus the tracked occurrence went unreported even though the file, rule and configuration were comparable. The whole report was not empty. The supported all-lines view reported both lines in the persistence branch and only the earlier line in the repair branch. The baseline with just the tracked tab and the no-tab repair control behaved as expected in both views. This is a documented output limit, not a missed vulnerability or a failure of the best supported reporting view.

We also replayed one exact Apache HBase maintenance change~\cite{hbase} in the same Java rule family. An independently rechecked source predicate found just one changed line in a 60-line documentation helper: line 42 changes only its leading tab indentation. Both native reporting settings found the one target at the parent and reported no tabs at the child. An adjacent repository revision, verified independently, has the exact same Java blob as the repair parent. Both reports name line 42 under both settings. This is a same-input control, not an extra repair or evidence of persistence through a file edit. The raw XML stores the input path, so two runs on the same source bytes can have different report digests. Our exact-output comparison above holds the local path fixed. We scored only the file that met the frozen indentation-only criterion. The resulting natural evidence is one additional change, not three histories or a claim about the original CI system.

\subsection{A complete report set can preserve untouched findings}

We qualified released CodeChecker 6.29.3 using its local \texttt{parse}, baseline export and \texttt{cmd diff} commands~\cite{codechecker}. Two unchanged upstream metadata-conversion tests passed. We supplied benign report metadata with known occurrence identities in eight cases, each checked under its new, resolved and unresolved modes. All 24 prospective set checks matched. These are prepared report sets, not scanner results or verified fixes. In particular, raw set membership is not server disposition. A maintenance change and a supported output setting answer different questions. The three public repairs anchor the code predicates. The controlled histories compare the surviving observation under a file inventory, a rule profile, an occurrence-complete view, and a combined set of module reports.

In the recommended accumulated input, an updated report directory for module A was combined with the retained directory for B. The CLI put A in its resolved set and B in its unresolved set, exactly as it did when supplied one complete reconciled directory. Comparing A alone against an A-only baseline made no claim about B. By contrast, our separately declared raw-partial replacement control compared A alone with a baseline for both modules: A and B were in its resolved set. No code change in B was verified. This is the partial-input boundary documented by CodeChecker; the stock accumulated workflow avoids it. The local comparison of a returned occurrence yields new, not an observed server Reopened transition. Separate configuration and branch controls still produced report-set differences, but neither qualified as a same-run history comparison. The server API, the analyzer and its incremental reconciliation were not run. A local analysis-status request returned a missing compile-metadata error, not evidence of zero successful analysis actions.

Table~\ref{tab:breadth} summarizes the rule-scope, occurrence-limit, and report-accumulation controls.

\begin{table*}[!ht]
\centering\small\setlength{\tabcolsep}{2.3pt}
\caption{Authored controls for rule selection, occurrence limits, and report accumulation. The HBase replay is a separate positive control.}\label{tab:breadth}
\begin{tabular}{p{0.19\textwidth}p{0.29\textwidth}p{0.44\textwidth}}
\toprule
Boundary & Native narrow or incomplete record & Supported evidence that distinguishes the cases \\
\midrule
Effective rule & Same empty Ruff report and selected file & Effective settings name F401 versus W292 \\
Occurrence limit & Same first-only Checkstyle report in both siblings & All-lines reporting names the tracked tab only when it remains \\
Local report accumulation & Raw partial CodeChecker input drops the untouched report & Accumulated and reconciled input keep B unresolved \\
\bottomrule\end{tabular}\end{table*}

\section{A Conservative Handoff}

\subsection{Decision rule}

Table~\ref{tab:records} shows which answers the tested records support.

\begin{table*}[!ht]
\centering\small\setlength{\tabcolsep}{2.3pt}
\caption{Matched conclusions by evidence boundary. These rows are not a common sample.}\label{tab:records}
\begin{tabular}{p{0.25\textwidth}p{0.32\textwidth}p{0.37\textwidth}}
\toprule
Record & What it correctly distinguished & What it did not establish \\
\midrule
Native diff-scoped report & New visible warning in the initial control & Repair versus an unchanged warning not shown \\
Native broad report & A still-emitted occurrence outside the display view & No warning versus missing selected-file coverage \\
Ruff inventory and settings & Selected file and whether the focal rule was enabled & Whether a genuine repair occurred \\
Checkstyle all-lines output & Which tracked tab occurrence remains & Whether another checker or rule was active \\
CodeChecker local accumulation & Which report is still in the supplied set & Analyzer coverage or server disposition \\
Supported SARIF CSV & Which location remained, after compatible input & Comparison of underlying code invariants \\
SpotBugs Update & Occurrence history and recurrence in its inputs & A causal distinction between repair and non-observation \\
\bottomrule\end{tabular}\end{table*}

A maintainer can use the existing mechanism appropriate to the question. Retain a broad per-result record or a link into a complete supported report when the concern can be scanned but not displayed. Retain selection and successful invocation information to distinguish a scan that saw no target from one that did not cover it. Preserve the occurrence's join key and explicit administrative disposition where one exists; neither field has to substitute for proof of a source repair. If the question is whether the source has changed in a particular way, check that condition directly against the named revision. This approach does not require claiming one universal repair detector.

The replay checks a study-local identifier and a digest of the normalized diagnostics. In the unchanged-record controls, the request and receipt come from the same retained row. Six mutations per project change the receipt while holding the request fixed. The focal occurrence annotation is supplied by our study; the replay does not recover it from untrusted input or independently verify the source revision or configuration. It reproduces the same observation states on the ten retained records and returns unknown for all twelve mismatches. The 329 to 385 bytes refer only to the normalized test envelope. The replay is not a provenance attestation or a repair proof. Its schema covers only the Python/Ruff file inventory and single-rule records. The worked handoff below uses additional native records, rather than attributing Checkstyle's occurrence settings or CodeChecker's multi-directory provenance to the Python replay.

We ran four diagnostic readers on six eligible later cases: two independently checked repairs, two unrelated edits with the finding present, and two runs that did not select the unchanged target. The first two readers close on an absent target, using either the diff-scoped view or the broad report. These are diagnostic heuristics, not vendor decisions. The visible-only heuristic gave two correct closures and four incorrect ones. The broad-report heuristic gave four correct answers and two incorrect closures. The two conservative readers keep on a report and otherwise abstain. One uses the broad report alone, and the other also checks scope. They made identical decisions: two correct keeps, no wrong closures, and four abstentions, including both actual repairs. The scope evidence did not improve closure on this cohort. It did explain all six observation states: the broad report alone identified two still-reported findings but left four quiet cases unexplained. All selected, eligible quiet cases in this cohort were actual repairs. Since the study contains no native quiet-but-persistent case under comparable selected scope, it cannot establish the reliability of a policy that closes on selected, complete non-observation. The return values are decision-rule diagnostics on a constructed six-case set, not an estimated closure accuracy or an observed change in reviewer behavior. The closure actions of the two conservative readers agree by construction. Only the observation explanation changes with scope. The distinction guides the next action: if the file was not selected, rerun the appropriate rule on it; if a comparable completed run selected the file and returned no observation, inspect the exact source change for a repair witness. The invalid runs are outside both six-case comparisons.

\subsection{Worked handoff and unknowns}

Consider the Checkstyle sibling that retains the tracked tab. We first locate the earlier occurrence by its stable declaration. The later run must select the same file and execute the same rule successfully. The first-occurrence view still reports a tab, but does not answer whether the tracked tab remains. The supported all-lines view does answer: it names the tracked occurrence, so keep it open. On the sibling where that occurrence is missing from the all-lines view, the independently checked indentation edit provides the repair witness. Without that witness, record comparable non-observation rather than closure. Ruff's effective settings supply the corresponding rule-eligibility check; for multiple module reports, use the supported accumulated CodeChecker input before comparing memberships. If an existing view supplies the needed evidence, no extra receipt is necessary.

Table~\ref{tab:readers} scores closure decisions and observation-state explanations separately.

\begin{table}[!ht]
\centering\small\setlength{\tabcolsep}{2.3pt}
\caption{Six eligible later cases: one repair, one unrelated edit, and one scan of a different file in each of two repositories. The conservative closure rules abstain when the target is absent by construction. This six-case illustration is not an estimated accuracy or an observed reviewer decision.}\label{tab:readers}
\begin{tabular}{p{0.34\columnwidth}p{0.12\columnwidth}p{0.09\columnwidth}p{0.13\columnwidth}p{0.19\columnwidth}}
\toprule
Diagnostic reader & Correct action & Wrong & Abstained & State explained / unknown \\
\midrule
Diff report, close if quiet & 2 & 4 & 0 & not asked \\
Broad report, close if quiet & 4 & 2 & 0 & not asked \\
Broad report, abstain if quiet & 2 & 0 & 4 & 2 / 4 \\
Broad report and scope, abstain if quiet & 2 & 0 & 4 & 6 / 0 \\
\bottomrule\end{tabular}\end{table}

We recommend preserving a separate state for an ineligible or unavailable run. This allows a triage system to show useful observations without turning an incomplete scan into a clean one. It also avoids a misleading failure rate. For example, a failed attempt to parse the interchange format has no meaningful zero-warning count. An available alternate supported record is a real solution when it answers the question; restricting scoring to one view when an operator can readily reach another would otherwise manufacture a failure. We report both, and specify which record a reader receives.

This is not a claim about the number of workflows that routinely omit such evidence. The tested records can be joined explicitly because we control their provenance and know their comparison configurations. In production, identifying the relevant analyzer and estimating the cost of repeated review would require observing admitted real workflows. We do not estimate reviewer effort, latency, or the value of retaining records after their retention policy expires.

\section{Limitations}

The main historical evidence covers three public maintenance repairs in two languages and two rule families. The Python controls and the Checkstyle paired comparison are authored. Our selection checks do not define rates across public projects. The Go comparisons measure benign formatting concerns. The SpotBugs updater runs include authored diagnostic inputs, not an execution of the full analyzer on all nine history fixtures. No model or hosted product was tested, and we observed no user decision or downstream security incident. Related work already gives stronger whole-history and issue-tracking systems than a latest-only report. We limit our inference to the records exercised and note which other tools were source-only.

Historical maintenance practice is not the same as a current scanner's behavior. A current lint version, when run on an exact older file, can report a valid reference condition without demonstrating how the historical repository's CI behaved. We explicitly observe the current released tool on staged exact source, not stored native results from the historical CI. The independently checked AST conditions do not constitute a complete semantic equivalence proof for the surrounding application. They establish a bounded source predicate about the named unused binding. Other rule families and changes that affect more than one file may require a different evidence witness or abstention.

\section{Conclusion}

A finding can disappear from a report without being fixed. In our study, broader reports recovered findings hidden by the display filter. Run records showed when the scanner did not check the relevant file or rule. History records tracked whether a finding reappeared, but did not establish why it had disappeared.

Maintainers do not need longer reports for every review. They need enough evidence to distinguish a hidden finding from one the tool did not check. If a comparable scan finds nothing, check the relevant source at that revision before closing the finding as fixed. When that evidence is missing, leave the status unresolved.

\clearpage
\appendix
\section{Reproducibility}

\subsection{Walkthrough of the NumPy case}

The parent of the named maintenance commit contains one import whose local binding is \texttt{struct\_ufunc}. The independent source admission identifies line 12 and verifies that the alias is not loaded, exported, or referenced in the complete inspected module. In the exact child, the import is absent, and the AST comparison attributes the edit in the admitted file to removal of that import. This establishes a narrowly defined repair of an unused binding, not equivalence of all import-time effects. The rule result uses the imported module's name while the source predicate uses its local alias. The verifier therefore ties both to the exact file and line indicated by the admitted reference. No line matching is attempted across unrelated files.

The experiment starts with a locally reconstructed baseline that renders the admitted parent diagnostic. We then compare the exact child and a separate controlled continuation of the parent. The controlled continuation adds only a comment, and the AST and original import binding are unchanged. The broad report includes the diagnostic in the controlled continuation; the diff-scoped report does not. The independently staged selection control instead names another file in the analysis arguments and omits the tracked file. In both the repair and the selection control, the broad export has no target. These are not three identical code states. They are two examples of different tool records losing a distinction between different states.

We do not use the initial native diagnostic to label the repair. We verify it against the admitted file evidence and use the linter output to score observation and visibility only. A separate filename inventory shows what was selected. The byte count in the body is computed over its compact representation with eligibility, exit status, selected paths, a rule string and the native output digest. The bound receipt in Section 6 encodes a distinct normalized record and has a different size. Neither count includes the source or full report bytes, and neither digest establishes source truth.

\subsection{Replaying the findings}

The HBase anchor receipts are \texttt{hbase.json}, \texttt{hbase\_chain.json}, and \texttt{hbase\_predecessor.json}. The chain file retains the acquisition label for repository-level persistence: its A/B blob equality makes that transition a same-input control, not an edit to the tracked file. \texttt{scope\_controls.json} contains the effective-rule and first-occurrence fixtures, and \texttt{breadth\_check.py} replays their retained records. \texttt{codechecker.json} contains local CodeChecker 6.29.3 comparison receipts. Checkstyle 14.4.0 replays depend on the \texttt{eachLine} setting; the CodeChecker results depend on how local directories are accumulated. The packet contains normalized evidence for the Go controls, the ten public-revision and locally staged observations, the native report comparison, and the prepared warning histories. The build checks the scope predicates against the independent recorded states, requires the reported comparator collisions to have equal digests, and checks the exact counts and joins used in its tables. It treats a missing report, a zero-warning report, and an ineligible run as different records. The raw source bytes and private worker logs are not in the packet; the exact public commits and versions identify the historical inputs. The packet includes literal benign Go reports and a verifier for their exact bytes. It also records exact source revisions and file digests for the historical pair; historical source and associated raw reports are not bundled, so their content hashes are acquisition receipts rather than independent verification within this packet. The Java crosswalk links actual scanner output and updater input hashes and checks expected state. Generated tables support a read-only replay of the retained data, not an independent rerun of the external acquisition. The literature sources, admission steps and local interventions remain separate from the tool outcomes.

A release version is necessary but not sufficient for reproducing one result. The Go reporter depends on the requested diff and analyzer scope. The public-file results depend on a pinned F401-only check and the actual selected paths. The SpotBugs result depends on the updater rather than the full analyzer executable, the optional recurrence policy, the reported coverage, and the sequence of supplied observations. A different input profile changes the question the tool is able to answer. Our reproducibility checks therefore preserve the configuration and provenance of the evidence instead of asking a reviewer to infer those from a successful build.

\begin{thebibliography}{99}
\bibitem{tricorder} Caitlin Sadowski, Jeffrey van Gogh, Ciera Jaspan, Emma Söderberg, and Collin Winter. Tricorder: Building a Program Analysis Ecosystem. ICSE 2015.
\bibitem{linteval} Tongwei Deng, Jinyu Zhu, Yue Cao, Chenxu Wang, Yanzhen Zou, and Bing Xie. LintEval: Benchmarking LLMs on Linter-Guided File Refactoring. 2026. arXiv:2610.20027v1.
\bibitem{linters} Qingyun Yang, Zejun Zhang, Dapeng Yan, Tian Zhang, Zhenchang Xing, Yi Li, and Zhiming Liu. Understanding Python Linters through a Comprehensive and Systematic Empirical Study. 2026. arXiv:2610.35485v1.
\bibitem{incsfs} Kunlin Liu, Zhenbang Chen, Piyi Zu, Yide Du, and Ji Wang. IncSFS: Incremental Full-Sparse Flow-Sensitive Pointer Analysis for C/C++. ASE 2026. doi:10.1145/3832783.3837496.
\bibitem{agentic} Charoenwet et al. AgenticSCR: An Autonomous Agentic Secure Code Review for Immature Vulnerabilities Detection. ASE 2026. doi:10.1145/3832783.3834523.
\bibitem{civer} Song et al. CIVER: Causal Intervention Verification for Reliable Code Review. 2026. arXiv:2610.36010v1.
\bibitem{mcr} Zheng et al. From Static to Dynamic: Benchmarking Real-World Code Review with MCR-Bench. PACMSE/ISSTA 2026. doi:10.1145/3832219.
\bibitem{swepr} Deepak Kumar. SWE-PRBench: Benchmarking AI Code Review Quality Against Pull Request Feedback. 2026. arXiv:2603.26130.
\bibitem{crbench} Pereira, Sinha, Ghosh, and Dutta. CR-Bench-v2: Evaluating the Real-World Utility of AI Code Review Agents. 2026. arXiv:2611.02566v2.
\bibitem{coderev} Ashley Zhang et al. CodeReviewBench: An Automated Benchmark for Evaluating the Software Factory. 2026. arXiv:2611.26942.
\bibitem{violation} Yu et al. ViolationTracker: Building Precise Histories for Static Analysis Violations. ICSE 2023. doi:10.1109/ICSE48619.2023.00171.
\bibitem{static} Junjie Li and Jinqiu Yang. Tracking the Evolution of Static Code Warnings: the State-of-the-Art and a Better Approach. TSE 2024. doi:10.1109/TSE.2024.3358283.
\bibitem{hu} Hu, Wang, Rubin, and Pradel. An Empirical Study of Suppressed Static Analysis Warnings. FSE 2025. doi:10.1145/3715729.
\bibitem{semgrep} Semgrep Docs. Findings in CI: Removed findings. Consulted November 2026.
\bibitem{deepfwi} Han Liu et al. DeepFWI: Identifying Bug-Sensitive Warnings With Multi-Modal Code-Warning Semantics. IEEE Transactions on Software Engineering, 52(5), 1756--1772, 2026. doi:10.1109/TSE.2026.3678424.
\bibitem{retrospective} Hong Jin Kang, Khai Loong Aw, and David Lo. Detecting False Alarms from Automatic Static Analysis Tools: How Far are We? ICSE 2022. doi:10.1145/3510003.3510214.
\bibitem{checkstyle} Checkstyle Contributors. Checkstyle 14.4.0. Command-line usage and FileTabCharacter (\texttt{eachLine}) rule. Consulted November 2026.
\bibitem{hbase} Apache HBase. HBASE-12519: Remove tabs used as whitespace. Commit 58b6b24c2999511daefa0dff2e2ae745cba24e35.
\bibitem{codechecker} CodeChecker Documentation. Report comparison, runs, and checker status. Consulted November 2026.
\bibitem{sonar} SonarSource. Issue management solution overview. SonarQube documentation; Community Build 26.11.0.134175 source.
\bibitem{spotbugs} SpotBugs Authors. SpotBugs 4.10.5, Update history workflow. Released October 2026.
\bibitem{ghsarif} GitHub Docs. SARIF support for code scanning. Consulted November 2026.
\bibitem{ghtriage} GitHub Docs. Triaging code scanning alerts in pull requests; Resolving code scanning alerts. Consulted November 2026.
\bibitem{rabbit} CodeRabbit Docs. Understand findings: Following the review across snapshots. Consulted November 2026.
\bibitem{copilot} GitHub Docs. Responsible use of GitHub Copilot code review. Consulted November 2026.
\bibitem{sarif} OASIS. Static Analysis Results Interchange Format (SARIF) Version 2.1.0. OASIS Standard.
\bibitem{ms} Microsoft. SARIF Tools v3.0.5; command documentation and released tests. 2025.
\bibitem{reviewdog} Reviewdog Contributors. Reviewdog v0.21.3. Local reporters and filter modes. November 2026.
\bibitem{golangci} GolangCI-Lint Contributors. GolangCI-Lint v2.15.0. CLI reference. October 2026.
\bibitem{ruff} Astral. Ruff 0.17.6 and unused-import (F401) rule. November 2026.
\bibitem{cp} Python CPython project. gh-105407: Remove unused imports in tools (\#105409). Commit b8c79b2b982cb36358ca0193ed307f8a63a20142.
\bibitem{np} NumPy project. STY: remove unused import. Commit 4438d2b59deec6a412e9b161321bfdd77e0b1eab.
\end{thebibliography}
\end{document}